\documentclass[letterpaper]{article} %
\usepackage[preprint]{aaai2027}  %
\usepackage[hyphens]{url}  %
\usepackage{graphicx} %
\usepackage{natbib}  %
\usepackage{caption} %
\usepackage{booktabs}
\usepackage{multirow}
\usepackage{amsmath,amssymb}
\usepackage{xspace}
\usepackage{tikz}
\usetikzlibrary{positioning,arrows.meta,fit,backgrounds}

\newcommand{\cora}{\textsc{Cora}\xspace}
\newcommand{\uplift}{\mathrm{Uplift}}
\newcommand{\topicset}{\mathcal{T}}

\newcommand{\NDrvBM}{0.91\xspace}

\newcommand{\NDrvCoraBM}{2.24\xspace}
\newcommand{\NDrvCoraBMNull}{0.85\xspace}
\newcommand{\NDrvCoraBMwfour}{5.41\xspace}
\newcommand{\NDrvCoraBMwfourNull}{0.69\xspace}
\newcommand{\NDrvCoraDensewfour}{3.10\xspace}

\newcommand{\NDrvCoraRr}{1.24\xspace}

\newcommand{\NDrvCoraRrwfour}{1.66\xspace}

\newcommand{\NDrvDense}{0.43\xspace}

\newcommand{\NDrvHyb}{0.33\xspace}

\newcommand{\NDrvRr}{1.15\xspace}

\newcommand{\NDrvShareMax}{20\%\xspace}
\newcommand{\NDrvShareMin}{6\%\xspace}
\newcommand{\NDrvSizeCoraBMA}{0.94\xspace}
\newcommand{\NDrvSizeCoraBMB}{1.49\xspace}
\newcommand{\NDrvSizeCoraBMC}{1.84\xspace}
\newcommand{\NDrvSizeCoraBMD}{2.24\xspace}
\newcommand{\NDrvSizeLabelBMA}{1.63\xspace}

\newcommand{\NDrvSizeLabelBMD}{1.26\xspace}
\newcommand{\NHumanAgreeN}{140\xspace}
\newcommand{\NHumanBig}{0.37\xspace}

\newcommand{\NHumanFrMax}{0.63\xspace}
\newcommand{\NHumanFrMin}{0.50\xspace}
\newcommand{\NHumanJudgeMax}{0.26\xspace}
\newcommand{\NHumanJudgeMin}{0.20\xspace}
\newcommand{\NHumanKappa}{0.85\xspace}

\newcommand{\NHumanN}{150\xspace}

\newcommand{\NHumanRelExcl}{0.32\xspace}

\newcommand{\NHumanRelShared}{0.36\xspace}

\newcommand{\NKappaSmallMax}{0.58\xspace}
\newcommand{\NKappaSmallMin}{0.46\xspace}
\newcommand{\NPermDiffMax}{+.064\xspace}
\newcommand{\NPermDiffMin}{+.017\xspace}

\newcommand{\NPermN}{10\xspace}

\newcommand{\NPoolAllBMFr}{+.014\xspace}

\newcommand{\NPoolAllBMFrSig}{0/5\xspace}

\newcommand{\NPoolAllDenseFr}{+.026\xspace}

\newcommand{\NPoolAllDenseFrSig}{2/5\xspace}

\newcommand{\NPoolAllHybFr}{+.025\xspace}

\newcommand{\NPoolAllHybFrSig}{3/5\xspace}

\newcommand{\NPoolAllRrFr}{+.002\xspace}

\newcommand{\NPoolAllRrFrSig}{0/5\xspace}

\newcommand{\NRrGainFrCgaCmv}{+.042\xspace}
\newcommand{\NRrGainFrCgaWiki}{+.082\xspace}
\newcommand{\NRrGainFrWebisCmv}{+.138\xspace}
\newcommand{\NRrGainMajCgaCmv}{+.088\xspace}
\newcommand{\NRrGainMajCgaWiki}{+.082\xspace}
\newcommand{\NRrGainMajWebisCmv}{+.083\xspace}

\title{What Passage-Level Judges Cannot See:\\Outcome Signals for Corpus-Level Questions}
\author{
    Paidi Geetesh Chandra\equalcontrib,
    Pratyush Chatterjee\equalcontrib
}
\affiliations{
    Indian Institute of Technology Kharagpur\\
    geeteshpaidi@kgpian.iitkgp.ac.in, pratyushchatterjee@kgpian.iitkgp.ac.in
}

\begin{document}

\maketitle

\begin{abstract}
An analyst who asks \textit{why} an outcome occurs across a labeled collection, such as why support calls
escalate, needs passages that illustrate conditions associated with the outcome. Whether a passage is such evidence
depends on a statistic over the whole collection, which no single passage reveals. We study this setting with \cora,
a simple probe that estimates a per-chunk outcome signal (topic uplift) once from existing labels and fuses it into
any retriever's ranking. System rankings change between two evaluation settings. When a known driver of the outcome
is planted into real conversations, BM25, dense retrieval, a hybrid and a cross-encoder re-ranker reach only
\NDrvHyb{}--\NDrvRr{}$\times$ the random rate, while \cora with BM25 retrieves driver evidence at \NDrvCoraBM$\times$ that rate at $\Delta{=}0.2$ and shows no above-random
enrichment when no driver exists. On three conversation corpora judged passage by passage by LLMs validated against two human
annotators, the re-ranker leads (\NRrGainFrCgaCmv to \NRrGainFrWebisCmv nDCG@10 over a hybrid). \cora improves dense
retrieval by about 0.10 on the 54 queries of the development corpus, but shows no consistent gain on the 108 queries
of the two held-out corpora and adds nothing on top of the re-ranker. These results are consistent with a limit of
passage-level judging: a judge that reads one passage at a time can reward only what is visible in it, which is what
a cross-encoder models. Corpus-level questions therefore need evaluation grounded in the collection, not only in the
passage.
\end{abstract}

\section{Introduction}
\label{sec:intro}

Retrieval-augmented generation answers a question from the passages most similar to it \citep{lewis2020rag}. Many
questions an organization asks of its own data are not about a passage but about a collection. Support calls are
escalated or not, discussion threads end in a moderator removal or stay civil, and a common question is
\textit{why} the outcome occurs. We take the retrieval task to be finding passages that illustrate conditions
associated with the outcome, conditions that are more frequent where it occurs, such as billing disputes or long
hold times; we make no causal claim. Such conditions rarely share vocabulary with the question,
and whether a passage is evidence for them is a property of the collection: it depends on how often the condition
co-occurs with the outcome across all documents.

Every standard way of improving a ranking, from cross-encoders and LLM re-rankers to query expansion and rank
fusion, estimates relevance to the question from the text
\citep{nogueira2019passage,sharifymoghaddam2025rankllmpythonpackagereranking,gao2022hyde,cormack2009rrf}. So do
the LLM judges that increasingly supply the relevance labels used to evaluate them
\citep{thomas2024llmjudge,faggioli2023perspectives}. A judge shown one passage and the question can assess whether
the passage \textit{plausibly} explains the outcome, but not whether its content is actually associated with the
outcome in this collection. This paper asks what that gap means for retrieval and for its evaluation.

We use a deliberately simple probe. \cora assigns every chunk an \textit{outcome signal}, the difference in outcome
rate between documents that contain the chunk's latent topic and documents that do not, and fuses its rank with any
base retriever's rank by weighted reciprocal rank fusion. It needs only labels that already exist, trains nothing,
and its promoted topics can be inspected. We then evaluate the same systems in two ways:

\begin{itemize}
  \item \textbf{Ground truth from the collection.} We plant a known driver of the outcome into real conversations
  by resampling the labels, so that relevance is defined by the collection statistic and known exactly. Similarity
  retrieval, including a strong cross-encoder re-ranker, reaches only \NDrvHyb{}--\NDrvRr{}$\times$ the random rate at every effect size; \cora
  recovers the driver, its lift grows with the collection (and with the effect at the larger weight), and it shows no
  above-random enrichment when no driver exists (\S\ref{sec:res:driver}).
  \item \textbf{Relevance from passage-level judges.} On three conversation corpora with 162 test queries
  written without access to the method, labeled by three small open-weights judges, a 30B open model and three
  Claude models (the latter agreeing with two human annotators with $\kappa$ ranging from \NHumanFrMin{} to \NHumanFrMax), the
  re-ranker gains \NRrGainFrCgaCmv--\NRrGainFrWebisCmv nDCG@10 over a hybrid retriever. \cora improves dense
  retrieval by about 0.10 on the development corpus CGA-CMV (54 queries) under every frontier judge and topic seed,
  but shows no consistent gain on the 108 queries of the two held-out corpora;
  on top of the re-ranker it adds nothing, and neither does applying it before the re-ranker
  (\S\ref{sec:res:main}).
\end{itemize}

We read these results together (\S\ref{sec:discussion}). In the planted setting the evidence is invisible in any
single passage and only a collection-level signal finds it. On the real corpora relevance is defined by what a
judge sees in one passage, and a model trained to estimate exactly that wins. The two settings differ in more than
the judging, so this does not isolate its effect, but the change in rankings is consistent with a limit of
passage-level judgment and suggests that progress on corpus-level questions cannot be measured with it alone.

Our contributions are: (1) a controlled \textbf{driver-recovery} test that separates collection-level relevance from
textual relevance and shows that neither similarity retrieval nor a cross-encoder recovers a planted driver;
(2) an evaluation of \textbf{outcome-signal fusion} on three corpora with five topic-model seeds, seven LLM judges
from small open models to frontier models, a human-labeled validation sample, a cross-encoder baseline and a permuted-label control,
reported with its negative results;
and (3) an analysis of \textbf{why the system rankings change}, with recommendations for evaluating retrieval for
corpus-level questions. Code, queries, runs and all judgments are available at
\url{https://github.com/GeeteshPaidi/cora-retrieval}.

\section{Related Work}
\label{sec:related}

\paragraph{Re-ranking, fusion and static priors.}
Cross-encoders \citep{nogueira2019passage,chen2024bgem3}, LLM re-rankers
\citep{sharifymoghaddam2025rankllmpythonpackagereranking}, query expansion \citep{gao2022hyde} and reciprocal rank
fusion \citep{cormack2009rrf} all improve a ranking with further estimates of relevance to the query.
Query-independent priors, such as URL priors for entry-page search \citep{kraaij2002prior} and static rank
\citep{richardson2006static}, are the closest precedent for a signal that ignores the query; ours is defined by the
outcome the question asks about. Corpus-level RAG builds summaries or graphs of the collection with an LLM
\citep{sarthi2024raptor,edge2024graphrag} and causal retrieval looks for causal relations stated in the text
\citep{wang2025causalrag}; both still assume the evidence can be recognized from the text. BRIGHT shows that
similarity retrievers struggle when relevance requires reasoning \citep{su2024bright}; here it requires a
statistic over the collection.

\paragraph{Explaining differences between collections.}
Log-odds lexicons \citep{monroe2008fightin}, label-conditioned topic models \citep{blei2007slda,roberts2014stm},
latent text treatments \citep{fong2016discovery,pryzant2018deconfounded,egami2022causal} and LLMs that propose and
verify hypotheses about labeled data \citep{zhong2022describing,zhong2023goal,zhou2024hypogenic,movva2025hypothesaes}
describe what distinguishes outcome classes. They output a description; we retrieve passages for a question. We
borrow only the difference-in-rates statistic of uplift modeling \citep{radcliffe2011uplift} and make no causal
claim \citep{feder2022causal}.

\paragraph{LLMs as relevance judges.}
LLM labels can approach human agreement on passage relevance \citep{thomas2024llmjudge} but carry model-specific
biases \citep{zheng2023judging}, and \citet{faggioli2023perspectives} caution that they judge what the model can see. We
report every result under judges from 4-bit 8B models to frontier models, validated against two human annotators,
and show that judge strength reduces noise but not the limitation we identify, which humans share.

\section{Task and Probe}
\label{sec:method}

\paragraph{Task.}
Each document $d_i$ in the collection has a binary outcome label $y_i$. Documents are split into chunks of $k{=}3$
consecutive utterances (stride 1), the retrieval unit. A \textit{corpus-level question} asks why the outcome occurs
across the collection. We use three tiers: \textit{outcome} questions (``what leads conversations to derail?''),
\textit{factor} questions about a named condition, and \textit{contrastive} questions about how the two classes
differ. A chunk is relevant if it contains conditions, behaviors or patterns that contribute to or explain the
outcome asked about, not if it merely exhibits the outcome or shares words with the question. This rubric measures passage-level
explanatory plausibility; corpus-grounded evidence additionally requires that the condition be associated with the
outcome across the collection, which no single passage shows.

\begin{figure*}[t]
  \centering
  \resizebox{\textwidth}{!}{\definecolor{accent}{HTML}{1F4E79}
\definecolor{ink}{HTML}{1E293B}
\definecolor{muted}{HTML}{5B6575}
\definecolor{rule}{HTML}{CBD5E1}
\definecolor{band}{HTML}{F1F5F9}
\definecolor{tA}{HTML}{2A9D8F}   %
\definecolor{tB}{HTML}{D1495B}   %
\definecolor{tC}{HTML}{E9A23B}   %
\begin{tikzpicture}[
  font=\sffamily\footnotesize, line cap=round, line join=round,
  card/.style={draw=rule, line width=.7pt, rounded corners=5pt, fill=white,
               minimum width=39.5mm, minimum height=33mm, inner sep=0},
  keycard/.style={card, draw=accent!70, line width=1pt},
  outcard/.style={card, draw=accent, line width=1.2pt, fill=accent!4},
  ttl/.style={font=\sffamily\bfseries\small, text=ink},
  keyttl/.style={ttl, text=accent},
  capt/.style={font=\sffamily\scriptsize, text=muted},
  flow/.style={-{Latex[length=2.2mm,width=1.8mm]}, line width=.9pt, muted!80},
  bandbox/.style={draw=rule, line width=.6pt, rounded corners=8pt, fill=band},
  bar/.style={fill=rule!70, rounded corners=.8pt},
  chip/.style={draw=rule, fill=white, rounded corners=2.5pt, minimum width=17mm,
               minimum height=2.4mm, inner sep=0, line width=.6pt},
]
\def\cA{0}\def\cB{4.55}\def\cC{9.1}\def\cD{13.65}
\def\rOff{0}\def\rOn{-4.95}
\def\tY{1.22}\def\cY{-1.33}   %

\fill[bandbox] (\cA-2.25,\rOff-1.9) rectangle (\cD+2.25,\rOff+2.25);
\fill[bandbox] (\cA-2.25,\rOn-1.9) rectangle (\cD+2.25,\rOn+2.25);
\draw[bandbox, fill=none] (\cA-2.25,\rOff-1.9) rectangle (\cD+2.25,\rOff+2.25);
\draw[bandbox, fill=none] (\cA-2.25,\rOn-1.9) rectangle (\cD+2.25,\rOn+2.25);
\node[anchor=west, font=\sffamily\bfseries\footnotesize, text=accent] (offh) at (\cA-2.0,\rOff+1.98) {OFFLINE};
\node[anchor=west, font=\sffamily\footnotesize, text=muted] at ([xshift=2mm]offh.east) {once per collection};
\node[anchor=west, font=\sffamily\bfseries\footnotesize, text=accent] (onh) at (\cA-2.0,\rOn+1.98) {ONLINE};
\node[anchor=west, font=\sffamily\footnotesize, text=muted] at ([xshift=2mm]onh.east) {for each query};

\node[card] (c1) at (\cA,\rOff) {};
\node[ttl] at (\cA,\rOff+\tY) {Labeled collection};
\foreach \x/\y in {-1.2/1,-0.4/0,0.4/1,1.2/0}{
  \begin{scope}[shift={(\cA+\x,\rOff+0.22)}]
    \draw[rule!90!black, fill=white, line width=.6pt]
      (-0.27,-0.36) -- (-0.27,0.36) -- (0.12,0.36) -- (0.27,0.21) -- (0.27,-0.36) -- cycle;
    \draw[rule!90!black, line width=.6pt] (0.12,0.36) -- (0.12,0.21) -- (0.27,0.21);
    \foreach \yy/\len in {0.16/0.3,0.03/0.38,-0.1/0.34,-0.23/0.38}
      \draw[rule!80!black, line width=.8pt] (-0.17,\yy) -- (-0.17+\len,\yy);
  \end{scope}
  \ifnum\y=1
    \node[circle, fill=accent, text=white, font=\sffamily\bfseries\tiny, minimum size=3.4mm, inner sep=0]
      at (\cA+\x,\rOff-0.45) {1};
  \else
    \node[circle, draw=rule!90!black, fill=white, text=muted, font=\sffamily\bfseries\tiny, minimum size=3.4mm,
      inner sep=0, line width=.6pt] at (\cA+\x,\rOff-0.45) {0};
  \fi}
\node[capt] at (\cA,\rOff+\cY) {binary outcome labels};

\node[card] (c2) at (\cB,\rOff) {};
\node[ttl] at (\cB,\rOff+\tY) {Overlapping chunks};
\def\ux{\cB-1.54}
\foreach \j in {1,...,6}{
  \fill[rule!85, rounded corners=2pt] (\ux+\j*0.54-0.54,\rOff+0.34) rectangle ++(0.46,0.32);
  \node[font=\sffamily\scriptsize, text=ink] at (\ux+\j*0.54-0.31,\rOff+0.5) {$u_{\j}$};}
\foreach \j/\c in {0/tB,1/tA,2/tA,3/tC}{
  \pgfmathsetmacro{\xl}{\ux+\j*0.54}
  \pgfmathsetmacro{\yy}{\rOff-0.04-\j*0.3}
  \fill[\c!16, draw=\c, line width=.7pt, rounded corners=2.5pt] (\xl,\yy) rectangle ++(1.54,0.23);
  \pgfmathtruncatemacro{\a}{\j+1}\pgfmathtruncatemacro{\b}{\j+3}
  \node[font=\sffamily\tiny, text=\c!70!black] at (\xl+0.77,\yy+0.115) {$u_{\a}$\,--\,$u_{\b}$};}
\node[capt] at (\cB,\rOff+\cY) {3 utterances each, shifted by 1};

\node[card] (c3) at (\cC,\rOff) {};
\node[ttl] at (\cC,\rOff+\tY) {Topics, without labels};
\foreach \c/\cx/\cy/\lx/\ly/\n in {tA/-0.85/0.38/-0.85/-0.12/1, tB/0.8/0.42/0.8/-0.08/2, tC/-0.05/-0.48/0.82/-0.6/3}{
  \fill[\c!12] (\cC+\cx,\rOff+\cy) ellipse (0.55 and 0.32);
  \draw[\c!80, line width=.6pt] (\cC+\cx,\rOff+\cy) ellipse (0.55 and 0.32);
  \foreach \dx/\dy in {-0.3/0.05,-0.12/0.15,0.08/0.02,0.25/0.12,-0.2/-0.12,0.02/-0.15,0.3/-0.08}
    \fill[\c] (\cC+\cx+\dx,\rOff+\cy+\dy) circle (1.25pt);
  \node[font=\sffamily\bfseries\scriptsize, text=\c!85!black] at (\cC+\lx,\rOff+\ly) {$t_{\n}$};}
\foreach \px/\py in {0.0/0.62,0.12/0.28,-1.35/-0.38,-0.98/-0.62,1.42/0.02,1.3/-0.42,0.6/-0.88}
  \fill[muted!45] (\cC+\px,\rOff+\py) circle (1.15pt);
\node[capt] at (\cC,\rOff+\cY) {frozen encoder + BERTopic};

\node[keycard] (c4) at (\cD,\rOff) {};
\node[keyttl] at (\cD,\rOff+\tY) {Topic uplift};
\def\zx{\cD-0.25}
\draw[muted!70, line width=.6pt] (\zx,\rOff+0.0) -- (\zx,\rOff+0.86);
\foreach \n/\c/\v/\yy in {1/tA/1.25/0.72,2/tB/-0.85/0.43,3/tC/0.5/0.14}{
  \fill[\c, rounded corners=1pt] (\zx,\rOff+\yy-0.1) rectangle (\zx+\v,\rOff+\yy+0.1);
  \node[anchor=west, font=\sffamily\bfseries\scriptsize, text=\c!85!black] at (\cD-1.8,\rOff+\yy) {$t_{\n}$};}
\node[font=\sffamily\tiny, text=muted] at (\zx,\rOff-0.1) {0};
\node[fill=band, rounded corners=3pt, inner sep=2.5pt, font=\tiny, text=ink, align=center] at (\cD,\rOff-0.6)
  {$\uplift(t)=P(y{=}1\mid t\in\topicset(d))$\\[1pt]$-\,P(y{=}1\mid t\notin\topicset(d))$};
\node[capt] at (\cD,\rOff+\cY) {from document labels (Eq.~\ref{eq:uplift})};

\draw[flow] (c1) -- (c2);
\draw[flow] (c2) -- (c3);
\draw[flow] (c3) -- (c4);

\newcommand{\cand}[5]{%
  \node[chip, #5] at (#1,#2) {};
  \fill[#4] (#1-0.68,#2) circle (2pt);
  \node[font=\sffamily\bfseries\tiny, text=ink] at (#1-0.44,#2) {#3};
  \draw[rule!90!black, line width=.7pt] (#1-0.2,#2) -- (#1+0.68,#2);}

\node[card] (c5) at (\cA,\rOn) {};
\node[ttl] at (\cA,\rOn+\tY) {Corpus-level question};
\node[draw=accent!60, fill=accent!7, rounded corners=6pt, text width=30mm, align=center,
      font=\sffamily\scriptsize\itshape, text=ink, inner sep=5pt, line width=.7pt] (bub) at (\cA,\rOn+0.1)
      {``What leads conversations\\to derail?''};
\fill[accent!7, draw=accent!60, line width=.7pt] ([xshift=-5mm,yshift=.35pt]bub.south) -- ++(0.08,-0.25) -- ++(0.26,0.25);
\fill[accent!7] ([xshift=-5.4mm,yshift=.9pt]bub.south) rectangle ++(0.46,0.06);
\node[capt] at (\cA,\rOn+\cY) {outcome, factor or contrastive};

\node[card] (c6) at (\cB,\rOn) {};
\node[ttl] at (\cB,\rOn+\tY) {Base retriever};
\foreach \L/\c [count=\r] in {A/tB,B/tC,C/tA,D/tB,E/tA}{
  \node[font=\sffamily\scriptsize, text=muted] at (\cB-1.25,\rOn+0.76-\r*0.29) {\r};
  \cand{\cB+0.05}{\rOn+0.76-\r*0.29}{\L}{\c}{}}
\node[capt] at (\cB,\rOn+\cY) {BM25, dense, hybrid, re-ranker};

\node[keycard] (c7) at (\cC,\rOn) {};
\node[keyttl] at (\cC,\rOn+\tY) {Weighted rank fusion};
\node[draw=rule!90!black, fill=white, rounded corners=6pt, font=\sffamily\scriptsize, text=ink,
      minimum height=5mm, inner xsep=4pt, line width=.6pt] (pb) at (\cC-0.98,\rOn+0.48) {base rank};
\node[fill=accent, rounded corners=6pt, font=\sffamily\bfseries\scriptsize, text=white,
      minimum height=5mm, inner xsep=4pt] (pu) at (\cC+0.92,\rOn+0.48) {uplift rank};
\node[font=\sffamily\bfseries\small, text=accent] at (\cC-0.08,\rOn+0.48) {+};
\node[fill=band, rounded corners=4pt, inner sep=3pt, text=ink, font=\scriptsize] at (\cC,\rOn-0.38)
  {$\dfrac{1}{60+r_B(c)}+\dfrac{w}{60+r_U(c)}$};
\node[capt] at (\cC,\rOn+\cY) {re-orders the top-$N$ (Eq.~\ref{eq:fusion})};

\node[outcard] (c8) at (\cD,\rOn) {};
\node[keyttl] at (\cD,\rOn+\tY) {Ranked evidence};
\foreach \L/\c/\mv/\up [count=\r] in {C/tA/2/1,A/tB/1/0,B/tC/1/0,E/tA/1/1,D/tB/1/0}{
  \node[font=\sffamily\scriptsize, text=muted] at (\cD-1.45,\rOn+0.76-\r*0.29) {\r};
  \ifnum\up=1
    \cand{\cD-0.15}{\rOn+0.76-\r*0.29}{\L}{\c}{draw=tA, line width=.9pt}
    \node[font=\sffamily\bfseries\tiny, text=tA!85!black, anchor=west] at (\cD+0.8,\rOn+0.76-\r*0.29)
      {$\blacktriangle$\,\mv};
  \else
    \cand{\cD-0.15}{\rOn+0.76-\r*0.29}{\L}{\c}{}
    \node[font=\sffamily\tiny, text=muted!80, anchor=west] at (\cD+0.8,\rOn+0.76-\r*0.29)
      {$\blacktriangledown$\,\mv};
  \fi}
\node[capt] at (\cD,\rOn+\cY) {high-uplift chunks move up};

\draw[flow] (c5) -- (c6);
\draw[flow] (c6) -- (c7);
\draw[flow] (c7) -- (c8);

\draw[-{Latex[length=2.4mm,width=2mm]}, line width=1.1pt, accent]
  (c4.south) -- (\cD,\rOff-2.4) -| node[pos=0.25, above, font=\sffamily\scriptsize, text=accent]
  {uplift of each top-$N$ candidate} (c7.north);
\end{tikzpicture}}
  \caption{\cora. Offline, once per collection: chunks are embedded with a frozen encoder and clustered by BERTopic
  without labels, and each topic's uplift (Eq.~\ref{eq:uplift}) is computed from the document labels. Online, per
  query: within the base retriever's top-$N$ candidates, the base rank and the rank of each chunk's uplift are
  combined by weighted reciprocal rank fusion (Eq.~\ref{eq:fusion}).}
  \label{fig:pipeline}
\end{figure*}
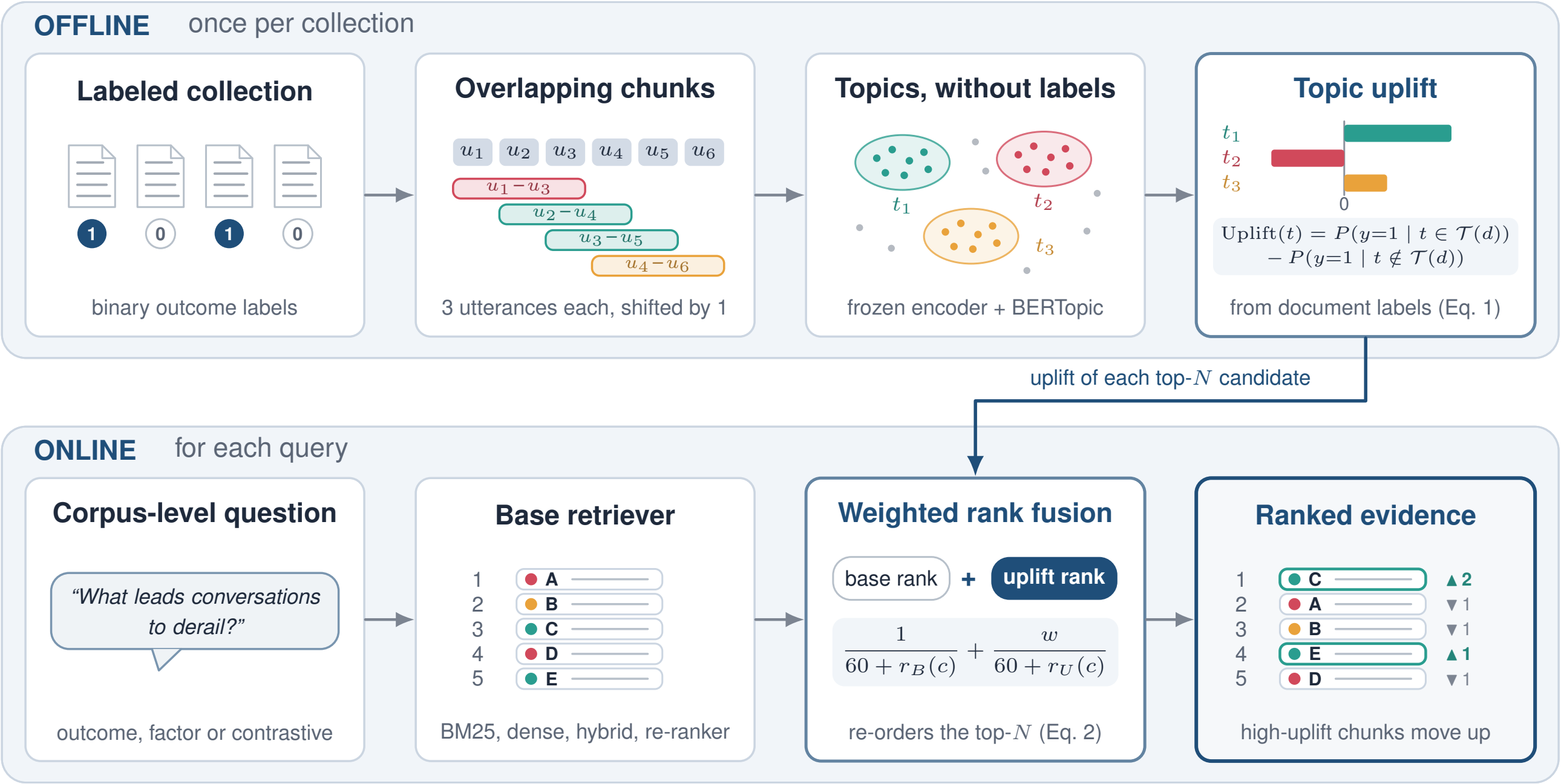

\paragraph{Topic uplift.}
We embed every chunk with a frozen encoder (\texttt{all-MiniLM-L6-v2}; \citealp{reimers2019sentence}) and cluster
the embeddings with BERTopic \citep{grootendorst2022bertopic} without labels. A document's topic set $\topicset(d)$
contains the topics of its chunks. For every topic present in at least $n_{\min}{=}30$ documents,
\begin{equation}
\uplift(t) = P\bigl(y{=}1 \mid t\in\topicset(d)\bigr) - P\bigl(y{=}1 \mid t\notin\topicset(d)\bigr),
\label{eq:uplift}
\end{equation}
estimated by counting documents. A chunk inherits the uplift of its topic; outlier chunks and chunks of rare topics
receive no signal. The statistic is one number per topic, so what it promotes can be audited
(Table~\ref{tab:topics}). Figure~\ref{fig:pipeline} summarizes the pipeline.

\paragraph{Fusion.}
Let $r_B(c)$ be a chunk's rank under the base retriever among its top-$N$ candidates and $r_U(c)$ the rank of its
uplift among the same candidates (descending; equal values share a rank, chunks without signal come last). \cora
orders the candidates by
\begin{equation}
\mathrm{score}(c) = \frac{1}{60+r_B(c)} + \frac{w}{60+r_U(c)} .
\label{eq:fusion}
\end{equation}
We use $N{=}1000$ ($N{=}100$ over the re-ranker) and $w{=}1$, fixed on the development corpus. Rank fusion needs no
normalization between a retrieval score and a difference of probabilities and lets neither ranking veto the other.
Uplift takes about a second to compute once topics are fitted, and fusion a few milliseconds per query.

\begin{table}[t]
\centering
\footnotesize
\begin{tabular}{@{}llrrr@{}}
\toprule
 & Top words & Docs & Uplift & $q$ \\
\midrule
\multirow{5}{*}{\shortstack[l]{CGA-\\CMV}} & antifa, proud & 74 & +.149 & .87 \\
 & view, op & 523 & +.144 & $<$.001 \\
 & doctor, medical & 43 & +.128 & 1.00 \\
 & lgbt, gay & 39 & $-$.141 & 1.00 \\
 & games, video & 58 & $-$.104 & 1.00 \\
\midrule
\multirow{5}{*}{\shortstack[l]{CGA-\\WIKI}} & taiwan, china & 32 & +.094 & .96 \\
 & npov, article & 62 & +.065 & .96 \\
 & criticism, tag & 32 & +.063 & .99 \\
 & english, pronunciation & 47 & $-$.118 & .96 \\
 & date, august & 33 & $-$.107 & .96 \\
\midrule
\multirow{5}{*}{\shortstack[l]{Webis-\\CMV}} & automation, jobs & 30 & +.232 & .07 \\
 & islam, muslims & 67 & +.143 & .07 \\
 & refugees, immigrants & 36 & +.132 & .32 \\
 & music, pop & 30 & $-$.171 & .21 \\
 & depression, mental & 43 & $-$.158 & .13 \\
\bottomrule
\end{tabular}
\caption{The three most promoted and two most demoted topics per corpus (seed 42): BERTopic top words, number of
documents containing the topic, uplift (Eq.~\ref{eq:uplift}) and Benjamini--Hochberg $q$-value of a $\chi^2$ test.}
\label{tab:topics}
\end{table}

\section{Experimental Setup}
\label{sec:setup}

\paragraph{Corpora.}
\textbf{CGA-CMV} (CGA-CMV-Large; \citealp{chang2019horizon,chang2022cgalarge}): 19.6k Reddit ChangeMyView conversations (79.8k chunks);
outcome = a comment was later removed for incivility; each derailed conversation is paired with a civil one from
the same thread. \textbf{CGA-WIKI} \citep{zhang2018cga}: 4.2k Wikipedia talk-page conversations (15.5k chunks);
outcome = a later personal attack; also paired. \textbf{Webis-CMV} \citep{alkhatib2020webiscmv}: a sample of ChangeMyView
threads capped at 30 utterances (96.7k chunks); outcome = the original poster was persuaded; unpaired. Every utterance that reveals the
outcome (moderator notices, bot messages, delta awards, the attacking comment and what follows) is removed before
chunking (Appendix~\ref{app:data}).

\paragraph{Queries.}
For each corpus an LLM (\texttt{gemini-3-flash-preview}; \citealp{gemini3flash}) drafted 60 queries, 20 per tier,
from 50 sampled conversations and their outcomes, with no access to topics, uplift or any retriever. Six per corpus
were set aside before any run; we report the remaining 54 per corpus, 162 in total.

\paragraph{Judges.}
We pool the top-50 of every system and variant (top-10 for later additions) and judge each (query, chunk) pair
without showing the outcome, eight chunks per call (prompt in Appendix~\ref{app:judging}). Three 4-bit
open-weights judges from different families label every pair: \texttt{Qwen3-8B} \citep{qwen3},
\texttt{Gemma-4-E4B} \citep{gemma4} and \texttt{Ministral-3-8B} \citep{ministral3}; the \textbf{majority} of the
three is the cheap label. \texttt{Qwen3-30B-A3B-Instruct} (4-bit AWQ, served with vLLM) labels every pair as well
(88k pairs). Finally, three frontier models, Claude Haiku, Sonnet and Opus, label the top-10 of every system in
Table~\ref{tab:main} (7.6k pairs per judge, through the \texttt{haiku}, \texttt{sonnet} and \texttt{opus} model
aliases of the Claude Code command-line client in November 2026, with tools disabled and the same prompt); their \textbf{majority} is our main label. The small judges agree moderately with each other (Cohen's
$\kappa$ \NKappaSmallMin--\NKappaSmallMax; Table~\ref{tab:agreement}).

\paragraph{Human validation.}
Two annotators independently labeled a blind sample of \NHumanN pooled pairs (50 per corpus, stratified by tier and
by whether only \cora retrieved the chunk) with the judges' instruction, without access to judge labels or systems.
They agree closely with each other ($\kappa{=}\NHumanKappa$). On the \NHumanAgreeN pairs where they agree, the
small judges reach only $\kappa$ \NHumanJudgeMin--\NHumanJudgeMax, the 30B judge \NHumanBig, and the Claude judges
\NHumanFrMin--\NHumanFrMax (Table~\ref{tab:human}). The small judges mark many chunks relevant because the
conversation is hostile in general or shares the query's subject; the frontier judges apply the criterion more
strictly. We therefore base conclusions on the frontier majority and report the cheaper judges for comparison.

\begin{table}[t]
\centering
\small
\begin{tabular}{@{}lccc@{}}
\toprule
Pair & $\kappa$ & Agree & $n$ \\
\midrule
Annotator A -- annotator B & 0.85 & 0.93 & 150 \\
Humans -- Qwen3-8B & 0.26 & 0.66 & 140 \\
Humans -- Gemma-4-E4B & 0.22 & 0.64 & 140 \\
Humans -- Ministral-3-8B & 0.20 & 0.61 & 140 \\
Humans -- Majority of 3 & 0.22 & 0.64 & 140 \\
Humans -- Qwen3-30B-A3B & 0.37 & 0.70 & 140 \\
\midrule
Humans -- Claude Haiku & 0.50 & 0.74 & 140 \\
Humans -- Claude Sonnet & 0.58 & 0.81 & 140 \\
Humans -- Claude Opus & 0.63 & 0.82 & 140 \\
Humans -- Majority of Claude & 0.59 & 0.80 & 140 \\
\bottomrule
\end{tabular}
\caption{Human validation on a blind sample of 150 pooled pairs (50 per corpus, stratified by
tier and by whether only \cora retrieved the chunk), labeled independently by two annotators with the judges'
instruction and without access to judge labels or systems. Human--judge rows use the 140
pairs on which the annotators agree.}
\label{tab:human}
\end{table}

\paragraph{Systems.}
BM25 (\texttt{bm25s}, $k_1{=}1.5$, $b{=}0.75$), dense retrieval with MiniLM, Hybrid (reciprocal rank fusion of the
two), and a \textbf{cross-encoder re-ranker}, \texttt{bge-reranker-v2-m3} \citep{chen2024bgem3,bgererankerv2m3}, applied to the
Hybrid top-100. Each is evaluated alone and with \cora.

\paragraph{Protocol.}
CGA-CMV is the development corpus: the fusion design was chosen on its test queries, so its numbers are not held
out. CGA-WIKI and Webis-CMV were run once with the frozen design. Because the topics depend on the random state of
UMAP and HDBSCAN, we fit BERTopic with \textbf{five seeds} and report \cora's gain as the mean and range over seeds.
We report nDCG@10 with unjudged chunks counted as non-relevant and test each difference with a paired sign-flip
permutation test over queries (10{,}000 draws, two-sided, uncorrected).

\section{Results}
\label{sec:results}

\begin{table}[t]
\centering
\footnotesize
\begin{tabular}{@{}lccccc@{}}
\toprule
 & \multicolumn{4}{c}{Lift@10 by effect $\Delta$} & \\
\cmidrule(lr){2-5}
System & 0 & .1 & .2 & .3 & 95\% CI \\
\midrule
BM25 & 0.91 & 0.91 & 0.91 & 0.91 & [0.6, 1.2] \\
Dense & 0.43 & 0.43 & 0.43 & 0.43 & [0.3, 0.6] \\
Hybrid & 0.33 & 0.33 & 0.33 & 0.33 & [0.1, 0.5] \\
Re-ranker & 1.15 & 1.15 & 1.15 & 1.15 & [0.9, 1.4] \\
\midrule
Label filter+BM25 & 1.06 & 1.11 & 1.26 & 1.40 & [0.9, 1.6] \\
\cora+BM25 & 0.85 & 1.65 & 2.24 & 2.15 & [1.0, 3.8] \\
\quad $w{=}4$ & 0.69 & 2.68 & 5.41 & 6.03 & [3.5, 8.4] \\
\cora+Dense, $w{=}4$ & 0.50 & 1.34 & 3.10 & 3.45 & [1.3, 5.1] \\
\cora+Re-ranker & 1.04 & 1.11 & 1.24 & 1.13 & [0.7, 1.6] \\
\quad $w{=}4$ & 0.83 & 1.29 & 1.66 & 1.71 & [0.9, 2.5] \\
\bottomrule
\end{tabular}
\caption{Planted-driver recovery on CGA-CMV (80k chunks, labels synthetic, ground truth known). Lift@10 is the
share of the top-10 that is driver evidence divided by its share in the collection (1 = random; that share, the random precision@10, is \NDrvShareMin--\NDrvShareMax
depending on the theme); $\Delta{=}0$ is
the null control. Means over 5 themes $\times$ 3 label draws $\times$ 5 generic questions; the 95\% interval at
$\Delta{=}0.2$ is a hierarchical bootstrap over themes and draws.
\cora fuses inside the base top-1000 (top-100 for the re-ranker) with $w{=}1$ unless stated.}
\label{tab:driver}
\end{table}

\begin{table*}[t]
\centering
\small
\begin{tabular}{@{}llcccccccc@{}}
\toprule
 & & \multicolumn{4}{c}{Majority of three 4-bit 8B judges} & \multicolumn{4}{c}{Majority of three Claude judges} \\
\cmidrule(lr){3-6}\cmidrule(lr){7-10}
 & Base & nDCG@10 & \cora $\Delta$ & range over seeds & sig. & nDCG@10 & \cora $\Delta$ & range over seeds & sig. \\
\midrule
\multirow{4}{*}{CGA-CMV} & BM25 & .591 & +.063 & [+.039, +.088] & 3/5 & .501 & +.014 & [$-$.002, +.030] & 0/5 \\
 & Dense & .705 & +.055 & [+.046, +.061] & 3/5 & .531 & +.097 & [+.082, +.122] & 5/5 \\
 & Hybrid & .745 & +.006 & [$-$.024, +.024] & 0/5 & .550 & +.059 & [+.045, +.069] & 2/5 \\
 & Re-ranker & \textbf{.833} & $-$.002 & [$-$.008, +.006] & 0/5 & \textbf{.592} & +.021 & [+.009, +.035] & 0/5 \\
\midrule
\multirow{4}{*}{CGA-WIKI} & BM25 & .580 & +.019 & [+.005, +.048] & 1/5 & .470 & +.024 & [+.018, +.037] & 1/5 \\
 & Dense & .642 & +.000 & [$-$.023, +.018] & 0/5 & .560 & $-$.016 & [$-$.025, $-$.001] & 0/5 \\
 & Hybrid & .735 & $-$.011 & [$-$.041, +.008] & 1/5 & .599 & $-$.020 & [$-$.038, $-$.009] & 0/5 \\
 & Re-ranker & \textbf{.817} & $-$.020 & [$-$.027, $-$.010] & 3/5 & \textbf{.681} & $-$.018 & [$-$.025, $-$.011] & 1/5 \\
\midrule
\multirow{4}{*}{Webis-CMV} & BM25 & .614 & +.014 & [+.007, +.020] & 0/5 & .488 & +.005 & [$-$.006, +.022] & 0/5 \\
 & Dense & .576 & +.002 & [$-$.005, +.011] & 0/5 & .283 & $-$.003 & [$-$.008, +.001] & 0/5 \\
 & Hybrid & .655 & +.025 & [+.015, +.032] & 1/5 & .384 & +.037 & [+.024, +.053] & 2/5 \\
 & Re-ranker & \textbf{.738} & +.002 & [$-$.003, +.010] & 0/5 & \textbf{.522} & +.004 & [$-$.002, +.009] & 0/5 \\
\midrule
\multirow{4}{*}{\shortstack[l]{All\\162 queries}} & BM25 & .595 & +.032 & [+.024, +.044] & 4/5 & .486 & +.014 & [+.010, +.021] & 0/5 \\
 & Dense & .641 & +.019 & [+.011, +.026] & 2/5 & .458 & +.026 & [+.020, +.034] & 2/5 \\
 & Hybrid & .711 & +.007 & [$-$.005, +.018] & 0/5 & .511 & +.025 & [+.020, +.028] & 3/5 \\
 & Re-ranker & .796 & $-$.007 & [$-$.012, $-$.002] & 0/5 & .598 & +.002 & [$-$.001, +.005] & 0/5 \\
\midrule
\multirow{4}{*}{\shortstack[l]{Held-out\\108}} & BM25 & .597 & +.017 & [+.007, +.028] & 1/5 & .479 & +.014 & [+.010, +.020] & 0/5 \\
 & Dense & .609 & +.001 & [$-$.013, +.009] & 0/5 & .422 & $-$.009 & [$-$.013, $-$.004] & 0/5 \\
 & Hybrid & .695 & +.007 & [$-$.004, +.015] & 0/5 & .492 & +.009 & [+.005, +.011] & 0/5 \\
 & Re-ranker & .777 & $-$.009 & [$-$.014, $-$.006] & 1/5 & .601 & $-$.007 & [$-$.012, $-$.005] & 0/5 \\
\bottomrule
\end{tabular}
\caption{Real corpora (54 test queries per corpus). nDCG@10 of each base retriever and the change when \cora fuses
topic uplift into it ($w{=}1$), averaged over five BERTopic seeds, with the range over seeds and the number of seeds
with a significant difference from the base retriever ($p{<}0.05$, paired sign-flip permutation test, 10{,}000 draws). The re-ranker is
\texttt{bge-reranker-v2-m3} over the Hybrid top-100; \cora fuses inside the same top-100. CGA-CMV is the
development corpus; CGA-WIKI and Webis-CMV are held out.}
\label{tab:main}
\end{table*}

\subsection{Recovering a Planted Driver}
\label{sec:res:driver}

In real collections the reasons for an outcome are unknown, so we first test the claim where they are known. We
keep the CGA-CMV texts, chunks, topics and embeddings and replace only the labels. For a theme defined by a word
list (money, religion, guns, health, school), a conversation is a driver conversation if any chunk mentions the
theme, and its label is drawn as $y\sim\mathrm{Bernoulli}(0.3+\Delta\cdot\mathrm{driver})$. Chunks that mention
the theme are the ground-truth evidence (\NDrvShareMin--\NDrvShareMax of the collection, depending on the theme).
Five generic questions (``What drives this outcome?'') never name the theme, as an analyst's question about an
unknown driver cannot. We measure Lift@10, the share of driver evidence in the top 10 divided by its share in the
collection, i.e.\ precision@10 relative to random ranking; $\Delta{=}0$ is a null control (Table~\ref{tab:driver}; Appendix~\ref{app:driver}).

\paragraph{No text-only ranker finds the driver.}
BM25 (lift \NDrvBM), dense retrieval (\NDrvDense), Hybrid (\NDrvHyb) and the cross-encoder (\NDrvRr) stay near or
below the random rate, and their lift does not move with $\Delta$: nothing in their rankings depends on the labels.
This holds by construction, which is the point. A stronger model of textual relevance is no closer to evidence
whose relevance is defined by the collection.

\paragraph{The outcome signal does.}
\cora with BM25 reaches \NDrvCoraBM$\times$ the random rate at $\Delta{=}0.2$ and \NDrvCoraBMwfour$\times$ with
$w{=}4$, recovers the driver in four of five themes at the default weight and in all five at $w{=}4$, and is at
or below the random rate when there is no driver (\NDrvCoraBMNull; \NDrvCoraBMwfourNull with $w{=}4$). Its lift
grows with the collection (\NDrvSizeCoraBMA at 8k chunks, \NDrvSizeCoraBMB at 20k, \NDrvSizeCoraBMC at 40k,
\NDrvSizeCoraBMD at 80k), because more topics reach the support threshold, while a label filter, which promotes every
chunk of a positive conversation, is better in the smallest collection (\NDrvSizeLabelBMA) and falls as the
collection grows (\NDrvSizeLabelBMD).

\paragraph{Fusion is bounded by the candidates.}
Fusion can only reorder the base retriever's candidates. Dense retrieval surfaces few driver chunks to begin with
and needs $w{=}4$ (\NDrvCoraDensewfour$\times$). Over the re-ranker, which keeps only 100 candidates selected for
textual relevance, \cora reaches \NDrvCoraRr$\times$ (\NDrvCoraRrwfour$\times$ with $w{=}4$): a strong first stage
can filter out the very evidence a collection-level signal would promote.

\subsection{Real Corpora}
\label{sec:res:main}

Table~\ref{tab:main} reports the real corpora under the majority of the small judges and under the majority of the
three Claude judges; Table~\ref{tab:main_appx} repeats it under the 30B judge and under
Claude Opus alone.

\paragraph{The re-ranker is the strongest base retriever.}
Under the frontier majority the cross-encoder improves the hybrid retriever by \NRrGainFrCgaCmv, \NRrGainFrCgaWiki
and \NRrGainFrWebisCmv nDCG@10 (\NRrGainMajCgaCmv, \NRrGainMajCgaWiki and \NRrGainMajWebisCmv under the small
judges). It is the strongest base retriever on every corpus, and on the two held-out corpora it gains far more than
any \cora configuration; only on the development corpus CGA-CMV does \cora over dense retrieval score higher than the re-ranker (.628
vs.\ .592). Fused into the re-ranker, \cora changes little
(+.021, $-$.018 and +.004 per corpus; \NPoolAllRrFr pooled, significant in \NPoolAllRrFrSig seeds). Moving the signal before the re-ranker, so that it
shapes the 100 candidates the cross-encoder sees, does not help either: the change over the re-ranker is between
$-$.002 and +.005 on every corpus, and applying it both before and after the re-ranker gives +.020, $-$.021 and +.010, about the same as fusing
after the re-ranker alone.

\paragraph{\cora helps mainly on the development corpus.}
On CGA-CMV, \cora improves dense retrieval by about 0.10 and Hybrid by about 0.06 under the frontier majority,
significant for every topic seed over dense retrieval; each of the three Claude judges alone gives the same picture
(+.084 to +.113 over dense retrieval). On CGA-WIKI it changes nothing or slightly hurts, and on Webis-CMV it helps
only the hybrid retriever (+.037). Pooled over the 162 queries the gains are \NPoolAllBMFr over BM25,
\NPoolAllDenseFr over dense retrieval and \NPoolAllHybFr over Hybrid (significant in \NPoolAllBMFrSig,
\NPoolAllDenseFrSig and \NPoolAllHybFrSig seeds), and on the two held-out corpora alone none is significant in any
seed. Under the noisier small judges the gains on CGA-CMV are spread differently (larger over BM25, smaller over
dense retrieval and Hybrid), so which configuration appears to benefit depends on the judge. For several cells the range over topic seeds is as wide as the mean
gain, so a single seed, as in most topic-model pipelines, can report a gain or a loss for the same configuration.

\paragraph{The gain depends on the real labels.}
With labels shuffled across conversations and uplift re-estimated (\NPermN shuffles), \cora lowers BM25 and Hybrid
by about .03 nDCG@10, because it still demotes outlier chunks, and real labels beat shuffled ones by \NPermDiffMin to
\NPermDiffMax pooled under every small judge and their majority (Table~\ref{tab:perm}, Appendix~\ref{app:perm};
the frontier judges labeled only the systems of Table~\ref{tab:main}).
Where \cora gains, the labels are the reason; where it does not, the label signal is roughly offset by the cost of
reordering.

\section{What the Two Evaluations Measure}
\label{sec:discussion}

\paragraph{The judge sees what the re-ranker sees.}
An LLM judge receives the question, a description of the corpus and outcome, and a batch of chunks that it rates
independently, with no corpus-level association statistics. It can recognize a chunk that plausibly explains why a conversation
derails, such as one with escalating accusations, and this is exactly the textual plausibility that a cross-encoder
is trained to estimate. It cannot know whether that kind of content is more common in derailed conversations of
this collection, which is what topic uplift measures. Under such labels, the outcome signal can only help when it
happens to promote chunks that also look relevant, and it costs whenever it promotes content whose relevance is
statistical rather than visible. The planted experiment defines relevance through the collection instead, and
there the ordering of the systems reverses. Because the planted setting also changes the labels, queries and
metric, this explanation is consistent with the reversal rather than isolated by it; judging one fixed pool of the planted
setting with and without collection statistics estimated independently, on held-apart conversations rather than
from \cora's own uplift, and scoring both sets of decisions against the known planted relevance would test it
directly.

\paragraph{Matched designs remove the signal the probe needs.}
Both CGA corpora pair every derailed conversation with a civil one from the same discussion, which balances subject
matter by design. Few topics differ in outcome rate: on CGA-CMV 2--5 of 162--171 supported topics have $p{<}0.05$
depending on the seed, and on CGA-WIKI 0--1 of 29--38, no more than chance would produce. In the unpaired
Webis-CMV collection 6--10 of 49--51 topics differ. The probe can only promote content the collection associates
with the outcome, and these corpora were built to contain little of it. Operational collections such as call logs
are not matched. What the signal promotes is mostly subject matter (Table~\ref{tab:topics}); the one topic that
survives multiple-testing correction on CGA-CMV, participants arguing about the discussion itself (523
conversations, +14.4 points), is the kind of conversational behavior an analyst would want surfaced, while the
other extremes are small topics whose uplift a handful of conversations can move.

\paragraph{A stronger judge, or a human, does not resolve it.}
Moving from small judges to frontier judges brings agreement with our annotators up to $\kappa$ \NHumanFrMin--\NHumanFrMax, and the cross-encoder remains the
strongest base retriever (Tables~\ref{tab:main} and~\ref{tab:main_appx}), with \cora consistently helpful only on
the development corpus. The ordering persists across judges
given the same passage-level instructions. Human annotators given the same passage-level rubric show the same pattern: in the human sample, chunks that only
\cora retrieved were judged relevant about as often as chunks a base retriever also retrieved (\NHumanRelExcl vs.\
\NHumanRelShared, averaged over both annotators). Passage-level judgment, by a model or a person, is not designed to
tell whether the content of a passage is associated with the outcome in the collection.

\paragraph{Implications for evaluation.}
Benchmarks for corpus-level questions should include relevance that is defined by the collection. Planted drivers
in real text give exact ground truth at no labeling cost; judges could be shown collection statistics alongside the
passage, or asked to judge sets of passages against the outcome distribution rather than single passages; and
systems should be compared with a cross-encoder baseline under both kinds of ground truth, since the ranking of
systems can reverse between them. For practitioners, the result is a division of labor: a re-ranker for whether a
passage reads as an explanation, a collection-level signal for whether that explanation is actually associated with
the outcome, applied before a first stage that would otherwise filter it out.

\section{Conclusion}
A retriever that never sees the outcome labels cannot rank by them, however good its model of textual relevance. A
simple outcome-signal fusion recovers planted drivers that BM25, dense retrieval and a cross-encoder all miss, but
on real corpora judged one passage at a time, even by frontier judges with moderate agreement with human annotators, it trails the
cross-encoder on the held-out corpora and helps consistently only the first-stage retrievers of the development corpus. Evaluating retrieval for corpus-level questions needs ground truth that reflects the collection.

\section*{Limitations}
The planted labels are synthetic and the themes are word lists that align with topics, so the driver experiment
shows what the signal can do when the association is strong and topical, not what to expect in practice; we did not
compare topic uplift with a simpler label-conditioned word-association baseline. The planted and real settings
differ in labels, queries, relevance definition and metric, so the change in system rankings is not attributable to
the judging alone. Contrastive questions credit patterns associated with either outcome, while \cora ranks by
signed uplift and so favors topics associated with the positive outcome. The
system comparison on the real corpora rests on LLM labels; the best judges agree with our two annotators only
moderately ($\kappa\le\NHumanFrMax$, against \NHumanKappa between the annotators), and the \NHumanN human-labeled
pairs validate the judges but are too few to rank systems, so differences of a few hundredths of nDCG@10 remain
uncertain. The frontier judges label only the top-10 of the main systems, so we report nDCG@10 and no deeper metric. Queries were drafted by an LLM shown
labeled conversations. The outcome signals are observational associations and promote content that co-occurs with
the outcome, not causes. Two of the three corpora are matched designs that suppress topic-level signal, and all
are English online discussions; we did not test call-center or clinical data. The design was tuned on CGA-CMV's
test queries. Stride-1 chunks overlap, so near-duplicate neighbors can occupy adjacent ranks.

\section*{Ethical Considerations}
We use public research corpora (ConvoKit, Webis-CMV-20) under their licenses and do not use usernames.
Outcome-associated evidence describes a collection and must not be read as evidence about individual users.
\textbf{AI use:} We used generative AI tools to copy-edit author-written prose, suggest changes to manuscript
organization, and assist with the experimental and analysis code. We reviewed and tested the code and take
responsibility for the manuscript and reported results.

\bibliography{cure}

\begin{thebibliography}{38}
\providecommand{\natexlab}[1]{#1}

\bibitem[{Al~Khatib et~al.(2020)Al~Khatib, V{\"o}lske, Syed, Kolyada, and
  Stein}]{alkhatib2020webiscmv}
Al~Khatib, K.; V{\"o}lske, M.; Syed, S.; Kolyada, N.; and Stein, B. 2020.
\newblock Exploiting Personal Characteristics of Debaters for Predicting
  Persuasiveness.
\newblock In \emph{Proceedings of the 58th Annual Meeting of the Association
  for Computational Linguistics}, 7067--7072.

\bibitem[{{BAAI}(2024)}]{bgererankerv2m3}
{BAAI}. 2024.
\newblock {BAAI/bge-reranker-v2-m3} Model Card.
\newblock \url{https://huggingface.co/BAAI/bge-reranker-v2-m3}.

\bibitem[{Blei and McAuliffe(2007)}]{blei2007slda}
Blei, D.~M.; and McAuliffe, J.~D. 2007.
\newblock Supervised Topic Models.
\newblock In \emph{Advances in Neural Information Processing Systems},
  volume~20. Curran Associates, Inc.

\bibitem[{Chang et~al.(2020)Chang, Chiam, Fu, Wang, Zhang, and
  Danescu-Niculescu-Mizil}]{chang2022cgalarge}
Chang, J.~P.; Chiam, C.; Fu, L.; Wang, A.; Zhang, J.; and
  Danescu-Niculescu-Mizil, C. 2020.
\newblock {ConvoKit}: A Toolkit for the Analysis of Conversations.
\newblock In \emph{SIGDIAL Conferences}, 57--60. Association for Computational
  Linguistics.

\bibitem[{Chang and Danescu-Niculescu-Mizil(2019)}]{chang2019horizon}
Chang, J.~P.; and Danescu-Niculescu-Mizil, C. 2019.
\newblock Trouble on the Horizon: Forecasting the Derailment of Online
  Conversations as they Develop.
\newblock In \emph{Conference on Empirical Methods in Natural Language
  Processing}, 4742--4753. Association for Computational Linguistics.

\bibitem[{Chen et~al.(2024)Chen, Xiao, Zhang, Luo, Lian, and
  Liu}]{chen2024bgem3}
Chen, J.; Xiao, S.; Zhang, P.; Luo, K.; Lian, D.; and Liu, Z. 2024.
\newblock {BGE} {M3}-Embedding: Multi-Lingual, Multi-Functionality,
  Multi-Granularity Text Embeddings Through Self-Knowledge Distillation.
\newblock \emph{arXiv preprint arXiv:2402.03216}.

\bibitem[{Cormack, Clarke, and B{\"u}ttcher(2009)}]{cormack2009rrf}
Cormack, G.~V.; Clarke, C. L.~A.; and B{\"u}ttcher, S. 2009.
\newblock Reciprocal Rank Fusion Outperforms {C}ondorcet and Individual Rank
  Learning Methods.
\newblock In \emph{Annual International ACM SIGIR Conference on Research and
  Development in Information Retrieval}, 758--759. ACM.

\bibitem[{Edge et~al.(2024)Edge, Trinh, Cheng, Bradley, Chao, Mody, Truitt,
  Metropolitansky, Ness, and Larson}]{edge2024graphrag}
Edge, D.; Trinh, H.; Cheng, N.; Bradley, J.; Chao, A.; Mody, A.; Truitt, S.;
  Metropolitansky, D.; Ness, R.~O.; and Larson, J. 2024.
\newblock From Local to Global: A Graph {RAG} Approach to Query-Focused
  Summarization.
\newblock \emph{arXiv preprint arXiv:2404.16130}.

\bibitem[{Egami et~al.(2022)Egami, Fong, Grimmer, Roberts, and
  Stewart}]{egami2022causal}
Egami, N.; Fong, C.~J.; Grimmer, J.; Roberts, M.~E.; and Stewart, B.~M. 2022.
\newblock How to Make Causal Inferences Using Texts.
\newblock \emph{Science Advances}, 8(42).

\bibitem[{Faggioli et~al.(2023)Faggioli, Dietz, Clarke, Demartini, Hagen,
  Hauff, Kando, Kanoulas, Potthast, Stein, and
  Wachsmuth}]{faggioli2023perspectives}
Faggioli, G.; Dietz, L.; Clarke, C. L.~A.; Demartini, G.; Hagen, M.; Hauff, C.;
  Kando, N.; Kanoulas, E.; Potthast, M.; Stein, B.; and Wachsmuth, H. 2023.
\newblock Perspectives on Large Language Models for Relevance Judgment.
\newblock In \emph{Proceedings of the 2023 ACM SIGIR International Conference
  on Theory of Information Retrieval}, 39--50.

\bibitem[{Feder et~al.(2022)Feder, Keith, Manzoor, Pryzant, Sridhar,
  Wood-Doughty, Eisenstein, Grimmer, Reichart, Roberts, Stewart, Veitch, and
  Yang}]{feder2022causal}
Feder, A.; Keith, K.~A.; Manzoor, E.; Pryzant, R.; Sridhar, D.; Wood-Doughty,
  Z.; Eisenstein, J.; Grimmer, J.; Reichart, R.; Roberts, M.~E.; Stewart,
  B.~M.; Veitch, V.; and Yang, D. 2022.
\newblock Causal Inference in Natural Language Processing: Estimation,
  Prediction, Interpretation and Beyond.
\newblock \emph{Transactions of the Association for Computational Linguistics},
  10: 1138--1158.

\bibitem[{Fong and Grimmer(2016)}]{fong2016discovery}
Fong, C.; and Grimmer, J. 2016.
\newblock Discovery of Treatments from Text Corpora.
\newblock In \emph{Proceedings of the 54th Annual Meeting of the Association
  for Computational Linguistics (Volume 1: Long Papers)}, 1600--1609.
  Association for Computational Linguistics.

\bibitem[{Gao et~al.(2023)Gao, Ma, Lin, and Callan}]{gao2022hyde}
Gao, L.; Ma, X.; Lin, J.; and Callan, J. 2023.
\newblock Precise Zero-Shot Dense Retrieval without Relevance Labels.
\newblock In \emph{Proceedings of the 61st Annual Meeting of the Association
  for Computational Linguistics (Volume 1: Long Papers)}, 1762--1777. Toronto,
  Canada: Association for Computational Linguistics.

\bibitem[{{Gemma Team}(2026)}]{gemma4}
{Gemma Team}. 2026.
\newblock Gemma 4 Technical Report.
\newblock \emph{arXiv preprint arXiv:2607.02770}.

\bibitem[{{Google DeepMind}(2025)}]{gemini3flash}
{Google DeepMind}. 2025.
\newblock Gemini 3 Flash Model Card.
\newblock \url{https://deepmind.google/models/model-cards/gemini-3-flash/}.

\bibitem[{Grootendorst(2022)}]{grootendorst2022bertopic}
Grootendorst, M. 2022.
\newblock {BERTopic}: Neural Topic Modeling with a Class-Based {TF-IDF}
  Procedure.
\newblock \emph{arXiv preprint arXiv:2203.05794}.

\bibitem[{Kraaij, Westerveld, and Hiemstra(2002)}]{kraaij2002prior}
Kraaij, W.; Westerveld, T.; and Hiemstra, D. 2002.
\newblock The Importance of Prior Probabilities for Entry Page Search.
\newblock In \emph{Proceedings of the 25th Annual International {ACM} {SIGIR}
  Conference on Research and Development in Information Retrieval}, 27--34.
  ACM.

\bibitem[{Lewis et~al.(2020)Lewis, Perez, Piktus, Petroni, Karpukhin, Goyal,
  K{\"u}ttler, Lewis, Yih, Rocktäschel et~al.}]{lewis2020rag}
Lewis, P.; Perez, E.; Piktus, A.; Petroni, F.; Karpukhin, V.; Goyal, N.;
  K{\"u}ttler, H.; Lewis, M.; Yih, W.-t.; Rocktäschel, T.; et~al. 2020.
\newblock Retrieval-Augmented Generation for Knowledge-Intensive {NLP} Tasks.
\newblock In \emph{Neural Information Processing Systems}.

\bibitem[{Liu et~al.(2026)Liu, Khandelwal, Subramanian et~al.}]{ministral3}
Liu, A.~H.; Khandelwal, K.; Subramanian, S.; et~al. 2026.
\newblock Ministral 3.
\newblock \emph{arXiv preprint arXiv:2601.08584}.

\bibitem[{Monroe, Colaresi, and Quinn(2008)}]{monroe2008fightin}
Monroe, B.~L.; Colaresi, M.~P.; and Quinn, K.~M. 2008.
\newblock Fightin' Words: Lexical Feature Selection and Evaluation for
  Identifying the Content of Political Conflict.
\newblock \emph{Political Analysis}, 16(4): 372--403.

\bibitem[{Movva et~al.(2025)Movva, Peng, Garg, Kleinberg, and
  Pierson}]{movva2025hypothesaes}
Movva, R.; Peng, K.; Garg, N.; Kleinberg, J.; and Pierson, E. 2025.
\newblock Sparse Autoencoders for Hypothesis Generation.
\newblock In \emph{Proceedings of the 42nd International Conference on Machine
  Learning}, volume 267 of \emph{Proceedings of Machine Learning Research},
  44997--45023. PMLR.

\bibitem[{Nogueira and Cho(2019)}]{nogueira2019passage}
Nogueira, R.; and Cho, K. 2019.
\newblock Passage Re-ranking with {BERT}.
\newblock \emph{arXiv preprint arXiv:1901.04085}.

\bibitem[{Pryzant et~al.(2018)Pryzant, Shen, Jurafsky, and
  Wagner}]{pryzant2018deconfounded}
Pryzant, R.; Shen, K.; Jurafsky, D.; and Wagner, S. 2018.
\newblock Deconfounded Lexicon Induction for Interpretable Social Science.
\newblock In \emph{Proceedings of the 2018 Conference of the North {A}merican
  Chapter of the Association for Computational Linguistics: Human Language
  Technologies, Volume 1 (Long Papers)}, 1615--1625. Association for
  Computational Linguistics.

\bibitem[{{Qwen Team}(2025)}]{qwen3}
{Qwen Team}. 2025.
\newblock Qwen3 Technical Report.
\newblock \emph{arXiv preprint arXiv:2505.09388}.

\bibitem[{Radcliffe and Surry(2011)}]{radcliffe2011uplift}
Radcliffe, N.~J.; and Surry, P.~D. 2011.
\newblock Real-World Uplift Modelling with Significance-Based Uplift Trees.
\newblock White Paper TR-2011-1, Stochastic Solutions.

\bibitem[{Reimers and Gurevych(2019)}]{reimers2019sentence}
Reimers, N.; and Gurevych, I. 2019.
\newblock Sentence-{BERT}: Sentence Embeddings using {S}iamese {BERT}-Networks.
\newblock In \emph{Conference on Empirical Methods in Natural Language
  Processing}, 3980--3990. Association for Computational Linguistics.

\bibitem[{Richardson, Prakash, and Brill(2006)}]{richardson2006static}
Richardson, M.; Prakash, A.; and Brill, E. 2006.
\newblock Beyond {PageRank}: Machine Learning for Static Ranking.
\newblock In \emph{Proceedings of the 15th International Conference on World
  Wide Web}, 707--715. ACM.

\bibitem[{Roberts et~al.(2014)Roberts, Stewart, Tingley, Lucas, Leder-Luis,
  Gadarian, Albertson, and Rand}]{roberts2014stm}
Roberts, M.~E.; Stewart, B.~M.; Tingley, D.; Lucas, C.; Leder-Luis, J.;
  Gadarian, S.~K.; Albertson, B.; and Rand, D.~G. 2014.
\newblock Structural Topic Models for Open-Ended Survey Responses.
\newblock \emph{American Journal of Political Science}, 58(4): 1064--1082.

\bibitem[{Sarthi et~al.(2024)Sarthi, Abdullah, Tuli, Khanna, Goldie, and
  Manning}]{sarthi2024raptor}
Sarthi, P.; Abdullah, S.; Tuli, A.; Khanna, S.; Goldie, A.; and Manning, C.
  2024.
\newblock {RAPTOR}: Recursive Abstractive Processing for Tree-Organized
  Retrieval.
\newblock In \emph{International Conference on Learning Representations},
  32628--32649.

\bibitem[{Sharifymoghaddam et~al.(2025)Sharifymoghaddam, Pradeep, Slavescu,
  Nguyen, Xu, Chen, Zhang, Chen, Xian, and
  Lin}]{sharifymoghaddam2025rankllmpythonpackagereranking}
Sharifymoghaddam, S.; Pradeep, R.; Slavescu, A.; Nguyen, R.; Xu, A.; Chen, Z.;
  Zhang, Y.; Chen, Y.; Xian, J.; and Lin, J. 2025.
\newblock {RankLLM}: A {P}ython Package for Reranking with {LLMs}.
\newblock In \emph{Proceedings of the 48th International ACM SIGIR Conference
  on Research and Development in Information Retrieval}, 3681--3690. ACM.

\bibitem[{Su et~al.(2025)Su, Yen, Xia, Shi, Muennighoff, Wang, Liu, Shi,
  Siegel, Tang, Sun, Yoon, Arik, Chen, and Yu}]{su2024bright}
Su, H.; Yen, H.; Xia, M.; Shi, W.; Muennighoff, N.; Wang, H.-y.; Liu, H.; Shi,
  Q.; Siegel, Z.~S.; Tang, M.; Sun, R.; Yoon, J.; Arik, S.~O.; Chen, D.; and
  Yu, T. 2025.
\newblock {BRIGHT}: A Realistic and Challenging Benchmark for
  Reasoning-Intensive Retrieval.
\newblock In \emph{The Thirteenth International Conference on Learning
  Representations}, 48941--48991.

\bibitem[{Thomas et~al.(2024)Thomas, Spielman, Craswell, and
  Mitra}]{thomas2024llmjudge}
Thomas, P.; Spielman, S.; Craswell, N.; and Mitra, B. 2024.
\newblock Large Language Models Can Accurately Predict Searcher Preferences.
\newblock In \emph{Proceedings of the 47th International ACM SIGIR Conference
  on Research and Development in Information Retrieval}, 1930--1940.

\bibitem[{Wang et~al.(2025)Wang, Han, Singh, Ma, and
  Chaudhary}]{wang2025causalrag}
Wang, N.; Han, X.; Singh, J.; Ma, J.; and Chaudhary, V. 2025.
\newblock {CausalRAG}: Integrating Causal Graphs into Retrieval-Augmented
  Generation.
\newblock In \emph{Findings of the Association for Computational Linguistics:
  ACL 2025}, 22680--22693. Vienna, Austria: Association for Computational
  Linguistics.

\bibitem[{Zhang et~al.(2018)Zhang, Chang, Danescu-Niculescu-Mizil, Dixon, Hua,
  Taraborelli, and Thain}]{zhang2018cga}
Zhang, J.; Chang, J.; Danescu-Niculescu-Mizil, C.; Dixon, L.; Hua, Y.;
  Taraborelli, D.; and Thain, N. 2018.
\newblock Conversations Gone Awry: Detecting Early Signs of Conversational
  Failure.
\newblock In \emph{Proceedings of the 56th Annual Meeting of the Association
  for Computational Linguistics (Volume 1: Long Papers)}, 1350--1361.
  Melbourne, Australia: Association for Computational Linguistics.

\bibitem[{Zheng et~al.(2023)Zheng, Chiang, Sheng, Zhuang, Wu, Zhuang, Lin, Li,
  Li, Xing, Zhang, Gonzalez, and Stoica}]{zheng2023judging}
Zheng, L.; Chiang, W.-L.; Sheng, Y.; Zhuang, S.; Wu, Z.; Zhuang, Y.; Lin, Z.;
  Li, Z.; Li, D.; Xing, E.~P.; Zhang, H.; Gonzalez, J.~E.; and Stoica, I. 2023.
\newblock Judging {LLM}-as-a-Judge with {MT}-Bench and Chatbot Arena.
\newblock In \emph{Advances in Neural Information Processing Systems 36
  (Datasets and Benchmarks Track)}.

\bibitem[{Zhong et~al.(2022)Zhong, Snell, Klein, and
  Steinhardt}]{zhong2022describing}
Zhong, R.; Snell, C.; Klein, D.; and Steinhardt, J. 2022.
\newblock Describing Differences between Text Distributions with Natural
  Language.
\newblock In \emph{Proceedings of the 39th International Conference on Machine
  Learning}, volume 162 of \emph{Proceedings of Machine Learning Research},
  27099--27116. PMLR.

\bibitem[{Zhong et~al.(2023)Zhong, Zhang, Li, Ahn, Klein, and
  Steinhardt}]{zhong2023goal}
Zhong, R.; Zhang, P.; Li, S.; Ahn, J.; Klein, D.; and Steinhardt, J. 2023.
\newblock Goal Driven Discovery of Distributional Differences via Language
  Descriptions.
\newblock In \emph{Advances in Neural Information Processing Systems},
  volume~36, 40204--40237. Curran Associates, Inc.

\bibitem[{Zhou et~al.(2024)Zhou, Liu, Srivastava, Mei, and
  Tan}]{zhou2024hypogenic}
Zhou, Y.; Liu, H.; Srivastava, T.; Mei, H.; and Tan, C. 2024.
\newblock Hypothesis Generation with Large Language Models.
\newblock In \emph{Proceedings of the 1st Workshop on NLP for Science
  (NLP4Science)}, 117--139. Association for Computational Linguistics.

\end{thebibliography}

\appendix

\section{Data Processing}
\label{app:data}
CGA-CMV-Large and CGA-WIKI are loaded from ConvoKit \citep{chang2022cgalarge} with their labels
(\texttt{has\_removed\_comment}, \texttt{conversation\_has\_personal\_attack}). In CGA-WIKI we drop the attacking
comment and everything after it; CGA-CMV conversations already end before the removed comment. Webis-CMV-20 threads
are sampled deterministically (one in ten by a hash of the thread id) and kept if the original post was not removed
and the thread has at least five comments; a document is the original post followed by the comment tree in
depth-first order, capped at 30 utterances, labeled by whether the original poster awarded a delta. In every corpus
we drop empty or deleted utterances, bot messages (AutoModerator, DeltaBot, CMVModBot), moderator notices, delta
awards and, in Webis-CMV, any mention of a delta. Chunks span three utterances with stride 1 (79,843 / 15,508 /
96,660 chunks; median 179 / 164 / 225 words). BERTopic uses UMAP (5 components, 15 neighbors, minimum distance 0,
cosine) and HDBSCAN (minimum cluster size 50, minimum samples 10) with seeds 42, 1, 2, 3 and 4.

\section{Judging}
\label{app:judging}
Every judge receives the same prompt, filled with the corpus and outcome description, the tier, the query and a
batch of eight chunks (each truncated to 2,500 characters):

{\small\begin{quote}
You are judging evidence for a corpus-level ``why'' question about conversations. Corpus: \{corpus description\}.
Query tier: \{tier\}. Query: \{query\}. Below are \{n\} candidate chunks, each a window of consecutive comments from
one conversation. The conversation's outcome is NOT shown to you. Judge every chunk independently of the others.
Mark a chunk as RELEVANT only if it contains conditions, behaviors, or conversational patterns that contribute to or
explain the outcome asked about in the query, not merely if it describes or exhibits the outcome or shares
vocabulary with the query. For contrastive queries, chunks showing antecedent patterns that prevent escalation are
also relevant. Otherwise mark it NOT\_RELEVANT. \{chunks\} Return JSON with one label per chunk.
\end{quote}}

The small judges run through Ollama (temperature 0, thinking disabled, default 4-bit checkpoints \texttt{qwen3:8b},
\texttt{gemma4:e4b-it-qat}, \texttt{ministral-3:8b}). \texttt{Qwen3-30B-A3B-Instruct-2507} runs as a 4-bit AWQ
checkpoint in vLLM with JSON output. The frontier judges (Claude Haiku, Sonnet and Opus) run through the Claude Code
command-line client in non-interactive mode (model aliases \texttt{haiku}, \texttt{sonnet}, \texttt{opus}; November 2026), with every tool disabled, an empty working directory, a one-line system
prompt asking for the requested JSON only, and the same user prompt; they judged the 150 human-labeled pairs before
the main pools. A label that could not be parsed counts as unjudged (0.7\% of pairs for Qwen3-8B, none for the
frontier judges, under 0.1\% for the others). A majority label requires at least two judges and counts a tie as
not relevant.

\begin{table}[t]
\centering
\small
\begin{tabular}{@{}lccc@{}}
\toprule
Cohen's $\kappa$ & CGA-CMV & CGA-WIKI & Webis-CMV \\
\midrule
Q8 -- G4 & 0.46 & 0.52 & 0.46 \\
Q8 -- M8 & 0.49 & 0.54 & 0.48 \\
G4 -- M8 & 0.53 & 0.58 & 0.55 \\
Q30 -- Q8 & 0.46 & 0.49 & 0.44 \\
Q30 -- G4 & 0.47 & 0.54 & 0.46 \\
Q30 -- M8 & 0.51 & 0.59 & 0.51 \\
Q30 -- Maj & 0.54 & 0.60 & 0.53 \\
\midrule
Relevant rate, Q8 & 0.44 & 0.39 & 0.37 \\
Relevant rate, G4 & 0.43 & 0.43 & 0.36 \\
Relevant rate, M8 & 0.50 & 0.48 & 0.36 \\
Relevant rate, Q30 & 0.53 & 0.47 & 0.34 \\
\bottomrule
\end{tabular}
\caption{Cohen's $\kappa$ between judges on every pair both labeled, and the share of pairs each judge labels
relevant. Q8 = Qwen3-8B, G4 = Gemma-4-E4B, M8 = Ministral-3-8B, Q30 = Qwen3-30B-A3B, Maj = majority of Q8, G4
and M8.}
\label{tab:agreement}
\end{table}

\begin{table*}[t]
\centering
\small
\begin{tabular}{@{}llcccccccc@{}}
\toprule
 & & \multicolumn{4}{c}{Qwen3-30B-A3B judge} & \multicolumn{4}{c}{Claude Opus judge} \\
\cmidrule(lr){3-6}\cmidrule(lr){7-10}
 & Base & nDCG@10 & \cora $\Delta$ & range over seeds & sig. & nDCG@10 & \cora $\Delta$ & range over seeds & sig. \\
\midrule
\multirow{4}{*}{CGA-CMV} & BM25 & .663 & +.042 & [+.019, +.057] & 3/5 & .503 & +.005 & [$-$.015, +.032] & 0/5 \\
 & Dense & .674 & +.030 & [+.008, +.043] & 0/5 & .519 & +.084 & [+.072, +.101] & 5/5 \\
 & Hybrid & .705 & +.025 & [+.013, +.035] & 0/5 & .530 & +.064 & [+.052, +.076] & 3/5 \\
 & Re-ranker & \textbf{.780} & $-$.009 & [$-$.014, $-$.004] & 0/5 & \textbf{.575} & +.013 & [$-$.001, +.022] & 0/5 \\
\midrule
\multirow{4}{*}{CGA-WIKI} & BM25 & .597 & +.015 & [+.005, +.021] & 0/5 & .481 & +.025 & [+.015, +.034] & 0/5 \\
 & Dense & .639 & $-$.005 & [$-$.029, +.009] & 0/5 & .549 & $-$.015 & [$-$.027, +.006] & 0/5 \\
 & Hybrid & .723 & $-$.013 & [$-$.033, $-$.005] & 0/5 & .598 & $-$.010 & [$-$.029, +.012] & 0/5 \\
 & Re-ranker & \textbf{.779} & $-$.021 & [$-$.028, $-$.013] & 2/5 & \textbf{.678} & $-$.025 & [$-$.033, $-$.022] & 2/5 \\
\midrule
\multirow{4}{*}{Webis-CMV} & BM25 & .577 & +.015 & [+.012, +.019] & 0/5 & .528 & +.017 & [+.006, +.026] & 0/5 \\
 & Dense & .447 & $-$.006 & [$-$.015, $-$.002] & 0/5 & .329 & +.001 & [$-$.007, +.008] & 0/5 \\
 & Hybrid & .521 & +.049 & [+.036, +.058] & 5/5 & .424 & +.040 & [+.020, +.054] & 4/5 \\
 & Re-ranker & \textbf{.616} & +.007 & [+.001, +.011] & 0/5 & \textbf{.561} & $-$.009 & [$-$.016, $-$.004] & 0/5 \\
\midrule
\multirow{4}{*}{\shortstack[l]{All\\162 queries}} & BM25 & .612 & +.024 & [+.017, +.030] & 3/5 & .504 & +.015 & [+.008, +.023] & 0/5 \\
 & Dense & .587 & +.006 & [+.000, +.016] & 0/5 & .466 & +.024 & [+.018, +.030] & 2/5 \\
 & Hybrid & .650 & +.020 & [+.013, +.027] & 2/5 & .517 & +.031 & [+.026, +.038] & 4/5 \\
 & Re-ranker & .725 & $-$.008 & [$-$.010, $-$.004] & 0/5 & .605 & $-$.007 & [$-$.011, $-$.002] & 0/5 \\
\midrule
\multirow{4}{*}{\shortstack[l]{Held-out\\108}} & BM25 & .587 & +.015 & [+.009, +.017] & 0/5 & .504 & +.021 & [+.019, +.024] & 0/5 \\
 & Dense & .543 & $-$.005 & [$-$.019, +.003] & 0/5 & .439 & $-$.007 & [$-$.014, $-$.000] & 0/5 \\
 & Hybrid & .622 & +.018 & [+.011, +.026] & 1/5 & .511 & +.015 & [+.004, +.026] & 1/5 \\
 & Re-ranker & .697 & $-$.007 & [$-$.011, $-$.003] & 0/5 & .620 & $-$.017 & [$-$.024, $-$.013] & 2/5 \\
\bottomrule
\end{tabular}
\caption{Real corpora (54 test queries per corpus). nDCG@10 of each base retriever and the change when \cora fuses
topic uplift into it ($w{=}1$), averaged over five BERTopic seeds, with the range over seeds and the number of seeds
with a significant difference from the base retriever ($p{<}0.05$, paired sign-flip permutation test, 10{,}000 draws). The re-ranker is
\texttt{bge-reranker-v2-m3} over the Hybrid top-100; \cora fuses inside the same top-100. CGA-CMV is the
development corpus; CGA-WIKI and Webis-CMV are held out. Same layout as Table~\ref{tab:main}, under the Qwen3-30B-A3B judge and under Claude Opus alone.}
\label{tab:main_appx}
\end{table*}

\section{Planted-Driver Details}
\label{app:driver}
The themes are word lists over the chunk text (money: money, tax, price, cost, wage, income, salary, debt, rent, pay,
dollars; religion: god, religion, church, bible, faith, christian, muslim, islam, atheist; guns: gun, firearm,
rifle, shooting, NRA, second amendment; health: doctor, health, medical, medicine, hospital, disease, vaccine,
patient; school: school, college, university, teacher, student, education, degree). The questions are ``Why does
this outcome happen in these conversations?'', ``What leads conversations to end with this outcome?'', ``What are
the main reasons behind this outcome across the corpus?'', ``Which conversational conditions explain why this
outcome occurs?'' and ``What drives this outcome?''. For the size comparison, conversations are kept independently
with probability 0.1, 0.25, 0.5 or 1; uplift is re-estimated on each subsample and label draw, and BM25 is rebuilt.
The re-ranker scores the Hybrid top-100 of each subsample once per question, since its ranking does not depend on
the labels.

\section{Permuted-Label Control}
\label{app:perm}
\begin{table}[h]
\centering
\footnotesize
\begin{tabular}{@{}llcccc@{}}
\toprule
Queries & Base & Real & Shuffled & Diff. & $p$ \\
\midrule
All & BM25 & +.029 & $-$.030 & +.060 & $<$.001 \\
 & Dense & +.026 & +.003 & +.024 & .002 \\
 & Hybrid & +.014 & $-$.031 & +.046 & $<$.001 \\
\midrule
Held-out & BM25 & +.012 & $-$.015 & +.027 & .005 \\
 & Dense & +.009 & +.005 & +.004 & .480 \\
 & Hybrid & +.011 & $-$.014 & +.025 & .001 \\
\bottomrule
\end{tabular}
\caption{Permuted-label control (seed-42 topics, majority label): change in nDCG@10 over the base retriever with the
real labels and with labels shuffled across conversations (mean over 10 shuffles), and
the difference with its paired bootstrap $p$. At least 98\% of every shuffled run's
top-10 was already judged.}
\label{tab:perm}
\end{table}

\end{document}